\pdfoutput=1
\documentclass{optica-article}

\journal{opticajournal}

\articletype{Research Article}

\usepackage{float}
\usepackage{placeins}

\newcommand{\SurfaceGenTitle}{SurfaceGen: Surface-by-Surface Lens Design and Continuation with Ray-Tracing Feedback}

\hypersetup{
  pdftitle={SurfaceGen: Surface-by-Surface Lens Design and Continuation with Ray-Tracing Feedback},
  pdfauthor={Yanghan Zhou, Weijian Hu, Xiaolong Qian, Yao Gao, and Kaiwei Wang}
}

\begin{document}

\title{\SurfaceGenTitle}

\author{Yanghan Zhou\authormark{1,2,$\dag$}, Weijian Hu\authormark{1,$\dag$}, Xiaolong Qian\authormark{1}, Yao Gao\authormark{1}, and Kaiwei Wang\authormark{1,*}}

\address{\authormark{1}College of Optical Science and Engineering, Zhejiang University, Hangzhou 310027, China\\
\authormark{2}School of Mathematics and Physics, Xiamen University Malaysia, Sepang, Selangor 43900, Malaysia\\
\authormark{$\dag$}These authors contributed equally to this work.}

\email{\authormark{*}wangkaiwei@zju.edu.cn}

\begin{abstract*}
Many learning-based lens design methods predict complete starting prescriptions in one pass from target specifications without incorporating the evolving optical state during construction. However, each optical surface changes ray propagation and shapes downstream design decisions, limiting open-loop prediction when upstream surfaces change or packaging constraints tighten. To address this, we propose SurfaceGen, a physics-guided sequential framework that learns ray-control strategies with live ray-tracing feedback for both surface-by-surface lens design and prescription continuation. At each step, a state-conditioned Transformer predicts the next surface's spacing, curvature, and material from target specifications, prescription history, and the current ray-traced optical state. To account for long-range inter-surface coupling, terminal optical lookahead evaluates candidate surfaces by temporarily completing and ray-tracing the full lens, while multi-anchor local search refines promising parameters. Compared with a history-only model, optical-state feedback reduces the median polychromatic RMS spot radius by 23.9\% and increases valid continuation rates from 27\% to 73\% and from 2\% to 35\% under $0.5\sigma$ and $1.0\sigma$ curvature perturbations, respectively. Under a 20\% reduction in allowable total track length, SurfaceGen still maintains 85\% physical validity. Across 100 test specifications, it achieves a 96\% success rate and a 10.12~$\mu$m median RMS spot radius, clearly outperforming both LensNet and DeepLens, while component-ablation and data-scaling tests confirm each module's contribution and consistent gains with larger training sets. These results demonstrate that integrating learned sequential priors with live ray-tracing feedback enables robust lens design and continuation beyond static starting-point generation.
\end{abstract*}

\begingroup
\begin{figure}[!t]
  \centering
  \includegraphics[width=\textwidth]{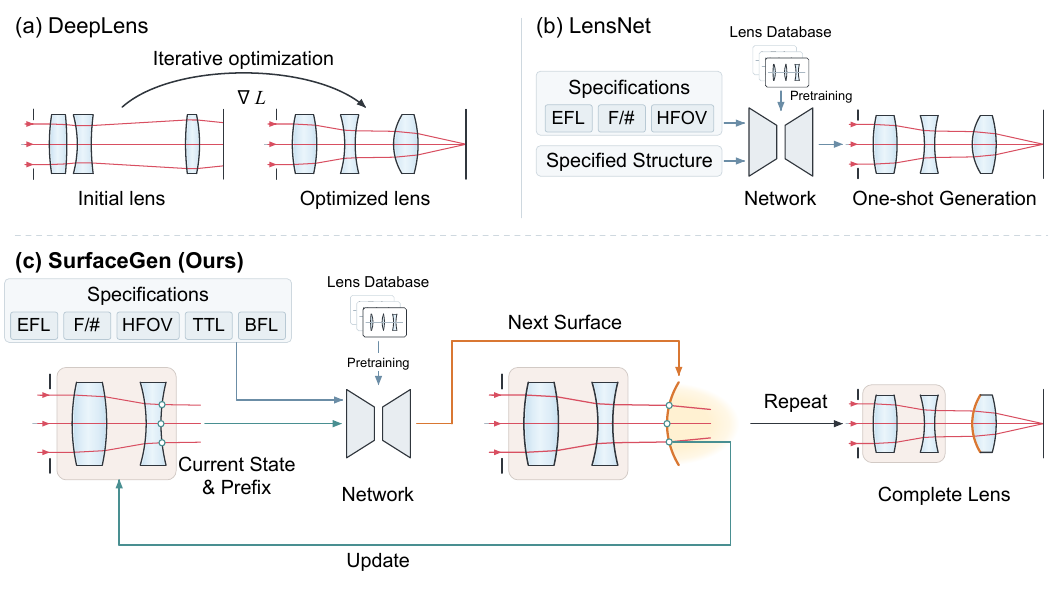}
  \caption{Lens design paradigms.
(a) DeepLens iteratively optimizes an initial lens prescription.
(b) LensNet predicts a complete starting prescription in one pass from specifications and a specified structure.
(c) SurfaceGen predicts one optical surface (orange) at a time from specifications, the generated prefix, and its ray-traced state. Ray tracing updates the state for the next prediction. All layouts and rays are schematic.}
  \label{fig:design-mechanisms}
\end{figure}
\endgroup

\section{Introduction}
\label{sec:introduction}

Imaging lens design requires balancing image quality, prescribed optical specifications, and packaging constraints. In a conventional workflow, designers select a lens configuration and an initial prescription before refining surface curvatures, axial spacings, and glass choices through numerical optimization. The design variables are strongly coupled, and the nonconvex search landscape makes optimization outcomes sensitive to initialization. Consequently, developing viable designs from scratch and adapting existing or partially specified prescriptions to new requirements can require repeated trial and error guided by expert judgment. These challenges motivate automated methods that reduce manual effort in constructing, adapting, and refining candidate designs.

Existing approaches to automated lens design can be broadly categorized according to their primary design mechanisms into physics-driven design methods and data-driven generation methods, represented by DeepLens and LensNet, respectively. As illustrated in Fig.~\ref{fig:design-mechanisms}(a), physics-driven methods search for suitable lens prescriptions based on optical performance evaluated through physical simulation. DeepLens~\cite{Yang2024DeepLens} employs differentiable ray tracing to optimize compound lenses from randomly initialized surfaces. Through curriculum learning, it progressively increases the aperture size and field of view, guiding the optimization from simpler imaging tasks toward the target specifications. The Differentiable Lens~\cite{Cote2023DifferentiableLens} incorporates glass material selection into differentiable optimization, enabling joint optimization of lens geometry and materials. To explore a broader design space, OptiNeuro~\cite{Gao2025OptiNeuro} progressively eliminates poorly performing candidates while refining the remaining designs. Other approaches jointly optimize discrete and continuous design variables to explore different lens configurations~\cite{Teh2025DiscreteContinuous}, while automatic successive optimization~\cite{Zhao2025Successive} constructs high-performance imaging systems from planar initial configurations. Beyond iterative parameter optimization, deep reinforcement learning~\cite{Yow2026DeepRL} constructs optical systems by selecting glass elements or air gaps based on the current optical layout and ray-traced observations. LensDesigner~\cite{Sun2026LensDesigner} extends physics-driven design to an agentic framework, in which a large language model (LLM) retrieves initial prescriptions and orchestrates optical optimization tools. It further accumulates reusable design heuristics from successful and failed tool trajectories without updating the model weights.

Data-driven generation methods, as represented in Fig.~\ref{fig:design-mechanisms}(b), leverage historical lens prescriptions to learn mappings from optical specifications to design parameters. Early database-extrapolation work~\cite{Cote2019Extrapolation} demonstrates the feasibility of learning such mappings for doublet lenses. Building on this approach, LensNet~\cite{Cote2021LensNet} employs a bidirectional recurrent neural network to model dependencies among optical surfaces and predict complete lens prescriptions from given specifications and lens structures. By combining prescription supervision with differentiable optical training, the network learns from historical designs while accounting for the optical performance of its predicted prescriptions. Once trained, it can generate lens starting points in a single forward pass. A subsequent extension~\cite{Cote2022SolutionSpace} adapts this approach to explore multiple microscope-objective solutions. To improve the diversity and controllability of generated prescriptions, a conditional variational autoencoder framework~\cite{Xu2026CVAE} incorporates additional requirements on lens structure, material, and axial length. Learning-based generation is further extended to stock-lens systems by combining a Transformer-based prescription predictor with aberration-guided lens replacement~\cite{Fu2026StockLens}, and to freeform imaging systems by incorporating optical performance into the training of a conditional generative adversarial network~\cite{Chen2026ConditionalGAN}. OPTIAGENT~\cite{Geng2026OptiAgent} post-trains an LLM on full-prescription generation and masked-prescription completion using ray-tracing-based reinforcement learning, followed by local optical optimization at inference.

Physics-driven methods exploit optical principles to guide lens design but often require extensive search and iterative optimization for individual design tasks, resulting in substantial computational costs. In contrast, data-driven methods leverage design knowledge learned from historical lens prescriptions to predict designs rapidly, yet exploiting the sequential nature of light propagation through live optical feedback during construction remains underexplored. As rays propagate through an optical system, each surface changes their positions, directions, and optical paths, thereby shaping the optical conditions for subsequent surfaces. This motivates formulating sequential lens construction as a closed-loop process guided by live ray-tracing feedback rather than open-loop starting-point generation. Conditioning each surface decision on the evolving physical ray state not only applies learned design priors to from-scratch design, but also naturally supports continuing and recovering partially constructed prescriptions when intermediate surfaces are perturbed or packaging constraints tighten.

In this work, we propose SurfaceGen, a physics-guided framework that constructs and continues lens prescriptions surface by surface using live ray-tracing feedback, as illustrated in Fig.~\ref{fig:design-mechanisms}(c). A state-conditioned Transformer learns sequential design priors from historical lens prescriptions and predicts the spacing, curvature, and material of each new surface based on target specifications, prescription history, and the current optical state. To account for the long-range interactions among optical surfaces, we introduce terminal optical lookahead (TOL), which evaluates candidate surface actions by temporarily completing the remaining prescription and assessing the resulting optical performance and physical feasibility. Multi-anchor local search (MALS) further refines candidate surface parameters based on these terminal evaluations. The selected surface is then incorporated into the optical system, and ray tracing provides updated physical feedback for the next design step. Through optical-state conditioning and TOL, SurfaceGen accounts for both the optical effects of preceding surfaces and the downstream consequences of each design decision.

In summary, the main contributions of this work are as follows:
\begin{itemize}
    \item We establish a physics-guided surface-by-surface framework for lens design and continuation that jointly considers learned design priors, live ray-traced optical states, and long-range inter-surface coupling.
    \item We show that optical-state conditioning enables robust continuation from perturbed prescriptions and that SurfaceGen adapts effectively to tighter axial-length constraints.
    \item We demonstrate higher generation success rates and improved polychromatic imaging quality over representative baselines, with each core component validated through ablation studies.
\end{itemize}

The remainder of this paper is organized as follows. Section~2 describes the proposed framework and its key components. Section~3 presents the experimental results and analysis. Section~4 concludes the paper.

\section{Methods}
\subsection{Optical state and action representation}

We simplify the lens design problem by formulating it as a sequential generation task conditioned on five optical specifications,
\begin{equation}
\mathbf{g}=
[\mathrm{EFL},\mathrm{F/\#},\mathrm{HFOV},\mathrm{TTL},\mathrm{BFL}].
\end{equation}

We consider optical systems with an object at infinity, a front aperture stop, and six air-spaced glass elements. In this setting, the 12 spherical or planar optical surfaces between the stop and the image plane form the action sequence. At generation step \(t\), the learned policy predicts the next surface according to
\begin{equation}
p_{\theta}\!\left(
\mathbf{a}^{(t)},m^{(t)}
\mid
\mathbf{h}^{(t)},\mathbf{s}^{(t)},\mathbf{g}
\right).
\label{eq:surface-policy}
\end{equation}
Here, \(\mathbf g\) contains the requested specifications and stays fixed throughout generation. The subscript \(\mathrm{req}\) distinguishes requested values from achieved values where needed. The generated prescription history is \(\mathbf h^{(t)}\), and \(\mathbf s^{(t)}\) is the current optical state. The continuous action \(\mathbf a^{(t)}\) specifies the new surface geometry, \(m^{(t)}\) specifies the medium after that surface, and \(\theta\) denotes the learnable policy parameters. The policy supplies surface proposals for subsequent physics-guided selection.

EFL is the effective focal length, F/\# is the geometric f-number, and HFOV is the half field of view in degrees. The total track length (TTL) is the axial distance from the front stop to the image plane, and its requested value sets an upper bound. The back focal length (BFL) is the axial distance from the last optical-surface vertex to the paraxial back focus. The requested BFL conditions the policy without an explicit terminal constraint. EFL and BFL are evaluated at the reference wavelength \(\lambda_0\). The entrance pupil diameter (EPD) equals the front-stop diameter and is set to \(\mathrm{EFL}_{\mathrm{req}}/(\mathrm{F/\#})_{\mathrm{req}}\) when generating from an empty prefix. The achieved geometric f-number is \(|\mathrm{EFL}|/\mathrm{EPD}\), so at that fixed EPD the achieved f-number and EFL magnitude have equal relative errors with respect to their requested values.

Before generating surface \(t\), the prescription history contains the preceding surfaces,
\begin{equation}
\mathbf{h}^{(t)}
=
\left(
\left(\mathbf{a}^{(1)},m^{(1)}\right),
\ldots,
\left(\mathbf{a}^{(t-1)},m^{(t-1)}\right)
\right),
\end{equation}
with an empty history at \(t=1\). Each entry records the geometry and outgoing medium of a committed surface.

The next surface has the continuous action
\begin{equation}
\mathbf{a}^{(t)}
=
\left[
\frac{d^{(t)}}{\mathrm{EFL}_{\mathrm{req}}},
\;
c^{(t)}\mathrm{EFL}_{\mathrm{req}}
\right],
\end{equation}
where \(d^{(t)}\) is the axial spacing preceding surface \(t\), and \(c^{(t)}\) is its curvature, with zero curvature for a plane. At \(t=1\), the spacing is measured from the stop. Scaling by the requested EFL makes both coordinates dimensionless. The material \(m^{(t)}\) specifies the medium following the surface and is selected from a fixed 101-entry vocabulary of optical glasses and air. Refractive indices use the Sellmeier 1 or Schott dispersion formula for each catalog glass.

The optical state \(\mathbf{s}^{(t)}\) describes a fixed bundle of pupil rays traced at \(\lambda_0\) through the current prescription prefix. The rays are recorded immediately after refraction at surface \(t-1\), before traversing \(d^{(t)}\) to the next surface. At \(t=1\), they are recorded just after the front stop. For field \(f\) and pupil sample \(j\), a valid ray contributes
\begin{equation}
\mathbf{r}_{f,j}^{(t)} =
\left[
\frac{x_{f,j}^{(t)}}{\mathrm{EPD}},
\frac{y_{f,j}^{(t)}}{\mathrm{EPD}},
\frac{\ell_{x,f,j}^{(t)}}{\ell_{z,f,j}^{(t)}},
\frac{\ell_{y,f,j}^{(t)}}{\ell_{z,f,j}^{(t)}},
\frac{\Delta\mathrm{OPL}_{f,j}^{(t)}}{\lambda_0}
\right].
\label{eq:state-ray}
\end{equation}
The normalized coordinates describe where the rays meet the current optical boundary, and the ratios of the direction components \(\ell_x,\ell_y,\ell_z\) give their propagation slopes. The relative optical path difference \(\Delta\mathrm{OPL}_{f,j}^{(t)}=\mathrm{OPL}_{f,j}^{(t)}-\mathrm{OPL}_{f,0}^{(t)}\) compares pupil ray \(j\) with the central pupil ray (\(j=0\)) at the same field, wavelength, and boundary. Both optical paths include the incident plane-wave phase reference. With OPL and \(\lambda_0\) in the same length unit, the normalized difference is expressed in waves.

Invalid-ray feature vectors are set to zero. The full state concatenates the five features of each ray in field--pupil--feature order,
\begin{equation}
\mathbf{s}^{(t)}
=\operatorname{Concat}_{f=1,\ldots,3;\,j=0,\ldots,8}
\bigl(\mathbf{r}_{f,j}^{(t)}\bigr)\in\mathbb R^{135},
\label{eq:optical-state}
\end{equation}
so the state has three fields, nine pupil rays per field, and five features per ray. The policy receives the step-wise standardized vector \(\widetilde{\mathbf s}^{(t)}\), and separate validity flags support physical checks. Section~\ref{sec:results-setup} specifies the ray samples, and Supplement~1 gives their exact pupil order.

Once a surface is selected, its action is appended to the prescription history and its axial spacing is subtracted from the remaining length budget. The ray tracer propagates the working ray bundle to the new surface and refracts it using the specified geometry and the incident and outgoing media. The resulting optical state \(\mathbf s^{(t+1)}\), updated history, and remaining budget condition the next policy prediction.

\subsection{State-conditioned Transformer policy}

\begin{figure}[htbp]
  \centering
  \includegraphics[width=\textwidth]{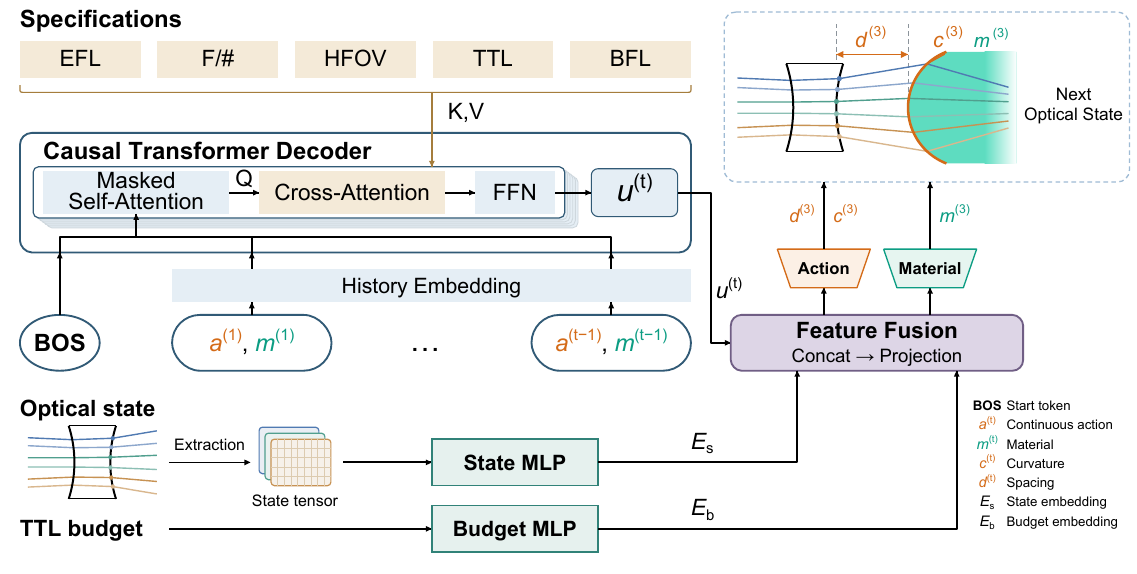}
  \caption{Architecture of the SurfaceGen policy at step~$t$. A causal Transformer decoder encodes prescription history via cross-attention to the five target specifications; its step-$t$ representation $\mathbf{u}^{(t)}$ is fused with MLP encodings of the current optical state (3 fields $\times$ 9 rays $\times$ 5 features) and remaining TTL budget. Separate heads predict a Gaussian mixture over next-surface spacing and curvature and a categorical distribution over materials. The optical schematic (illustrated for $t=3$) shows the predicted spacing, curvature, and material defining the new surface to yield the next optical state.}
  \label{fig:policy-architecture}
\end{figure}

The policy combines prescription history, requested specifications, ray state, and remaining TTL budget (Fig.~\ref{fig:policy-architecture}). Each history token sums a multilayer perceptron (MLP) action encoding with learned material and positional embeddings. A trainable start token represents the empty prefix. Shifting the action sequence by one position and applying causal self-attention restricts predictions at step \(t\) to surfaces \(1,\ldots,t-1\). Frozen input normalizers use step-specific action and state statistics and shared specification and budget statistics.

The five specifications form separate condition tokens, each combining a shared value encoder with an embedding identifying the optical quantity. Following the Transformer decoder architecture~\cite{Vaswani2017Attention}, each decoder layer uses causal self-attention over history, cross-attention to these specification tokens, and a feed-forward network. The layer-normalized output at the current position, \(\mathbf u^{(t)}\), represents the prefix conditioned on the requested system.

After attention, independent MLPs encode the standardized ray state \(\widetilde{\mathbf s}^{(t)}\) and the standardized remaining budget \(\widetilde b^{(t)}\). The physical budget is \(b^{(t)}=\mathrm{TTL}_{\mathrm{req}}-\sum_{i=1}^{t-1}d^{(i)}\) and covers the remaining surface spacings and the final image gap. It is determined by the history and target TTL in Eq.~\eqref{eq:surface-policy}. The embeddings are fused with the history representation to predict the next surface:
\begin{equation}
\mathbf{z}^{(t)}
=
F_{\mathrm{fuse}}\!\left(
\left[
E_b\!\left(\widetilde b^{(t)}\right),
\mathbf{u}^{(t)},
E_s\!\left(\widetilde{\mathbf s}^{(t)}\right)
\right]
\right),
\end{equation}
where brackets denote concatenation and \(F_{\mathrm{fuse}}\) is a normalized nonlinear projection. The reported model has six decoder layers and a 384-dimensional embedding; full architecture settings are given in Supplement~1.

To represent alternative geometric continuations, the continuous-action head uses a mixture density network~\cite{Bishop1994MDN} to map \(\mathbf{z}^{(t)}\) to a Gaussian mixture with \(K=5\) components:
\begin{equation}
p_{\theta}\!\left(\mathbf{a}^{(t)}\mid\mathbf{z}^{(t)}\right)
=
\sum_{k=1}^{K}
\alpha_k^{(t)}
\mathcal{N}\!\left(
\mathbf{a}^{(t)};
\boldsymbol{\mu}_k^{(t)},
\operatorname{diag}\!\left[\left(\boldsymbol{\sigma}_k^{(t)}\right)^2\right]
\right).
\end{equation}
Here, \(\alpha_k^{(t)}\), \(\boldsymbol\mu_k^{(t)}\), and \(\boldsymbol\sigma_k^{(t)}\) are the softmax-normalized weight, mean, and standard deviation of component \(k\). The network predicts Gaussian parameters in standardized action space. In this equation they are expressed in the dimensionless physical coordinates: means are rescaled and shifted, and standard deviations rescaled, using the step-specific action normalizer. Supplement~1 gives the log-scale clipping convention.

The material choice is predicted from the same fused representation by a separate categorical softmax head. Together, the two heads define the joint policy
\begin{equation}
p_{\theta}\!\left(\mathbf{a}^{(t)},m^{(t)}\mid\mathbf{z}^{(t)}\right)
=
p_{\theta}\!\left(\mathbf{a}^{(t)}\mid\mathbf{z}^{(t)}\right)
p_{\theta}\!\left(m^{(t)}\mid\mathbf{z}^{(t)}\right).
\end{equation}
This factorization assumes conditional independence between geometry and material given \(\mathbf{z}^{(t)}\). The deterministic policy proposal selects the component--material pair maximizing \(\alpha_k^{(t)}p_\theta(m\mid\mathbf z^{(t)})\) and uses the selected component mean as its continuous action. The physics-guided procedure below uses this deterministic proposal to complete rollout suffixes and as a fallback action; its diverse candidate pool is ranked separately by the joint mixture density.

\subsection{Physics-guided sequential generation}

\begin{figure}[htbp]
  \centering
  \captionsetup{skip=5pt}
  \includegraphics[width=\textwidth]{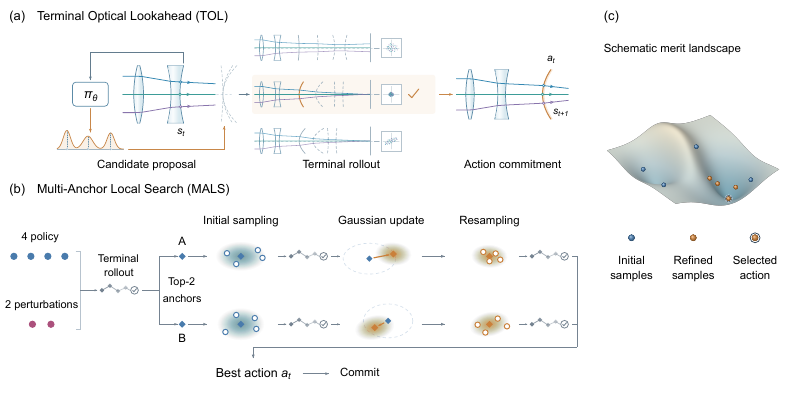}
  \caption{Physics-guided sequential generation. (a) TOL: candidate next surfaces are temporarily completed by the deterministic policy for feasibility and terminal-merit evaluation; only the lowest-merit valid surface is committed, followed by a ray-state update. Blue, orange, and dashed curves mark the committed prefix, committed surface, and temporary suffixes (three alternatives shown). (b) MALS: four policy candidates and two perturbations undergo terminal rollouts to select up to two lowest-merit valid anchors. Each fixed-material branch samples nearby actions from a local Gaussian, updates the distribution from valid rollouts, and resamples; final selection spans all valid evaluated actions. (c) Schematic terminal-merit landscape over surface spacing and curvature at fixed prefix, specifications, and material. All layouts, spots, distributions, and the landscape are schematic.}
  \label{fig:cem-lite}
\end{figure}

Optical surfaces are strongly coupled, so the quality of an individual surface action cannot be reliably judged from its immediate consequences alone. SurfaceGen therefore uses terminal optical lookahead (TOL) to evaluate state-conditioned candidate actions through terminal rollouts completed by the fixed deterministic policy. The learned distribution in Eq.~\eqref{eq:surface-policy} guides proposals, and terminal ray tracing guides current-action selection by downstream optical performance and feasibility (Fig.~\ref{fig:cem-lite}(a)).

For a candidate \((\mathbf a,m)\) at step \(t\), a temporary copy of the prefix receives the proposed surface. The policy completes surfaces \(t+1,\ldots,12\), updating ray state and TTL budget after each action. Rollouts require finite actions, positive spacings except for a permitted zero stop-to-first-surface gap, valid clear apertures derived without aperture clipping, and at least one valid pupil ray in every state field. Completed prescriptions place the image plane at the paraxial back focus for terminal evaluation.

Terminal validity additionally requires valid first-order quantities, finite spot radii, and at least one valid sampled pupil ray per evaluation field--wavelength pair. For reported specification compliance, TTL, measured from stop to reported image plane, must not exceed the requested upper bound. Geometric checks require defined sag, minimum glass and internal-air thicknesses of 0.5 and 0.2~mm over common clear apertures, and nonnegative stop-to-first-surface center spacing and minimum radial separation. Candidates passing these checks are ranked by terminal merit,
\begin{equation}
J
=
\left(\frac{\epsilon_{\mathrm{EFL}}}{0.06}\right)^2
+
\left(\frac{\epsilon_{\mathrm{F/\#}}}{0.06}\right)^2
+
\frac{\overline r_{\mathrm{RMS}}}{5r_{\mathrm{Airy}}},
\label{eq:terminal-merit}
\end{equation}
where \(\epsilon_{\mathrm{EFL}}\) and \(\epsilon_{\mathrm{F/\#}}\) are absolute relative errors with respect to the requested values, and \(r_{\mathrm{Airy}}=1.22\lambda_0(\mathrm{F/\#})_{\mathrm{req}}\) is the Airy radius at the reference wavelength. Both radii use the same length unit. The scales 0.06 and 5 balance specification accuracy and spot size.

The spot term \(\overline r_{\mathrm{RMS}}\) is the arithmetic mean of polychromatic RMS radii over the evaluation fields. Within each field, squared distances from its reference-wavelength chief-ray image point are averaged over valid pupil rays at each wavelength. These mean squared distances are averaged with equal wavelength weights and square-rooted to obtain the field's RMS radius. Section~\ref{sec:results-setup} specifies the fields, wavelengths, and ray densities. Supplement~1 gives the pupil sampling rule and geometric checks.

Each planning step evaluates four policy-supported candidates and two continuous perturbations (Fig.~\ref{fig:cem-lite}(b)). Mixture means and nearby offsets paired with high-probability materials are ranked by joint continuous mixture density and material probability. The deterministic proposal is retained alongside three candidates selected for geometric and material diversity. Two opposite perturbations of the deterministic action use the leading axis of a frozen prediction-error covariance, retaining its material. All six undergo terminal rollout; Supplement~1 details their construction.

Policy-generated candidates provide useful initial proposals but may not sufficiently explore promising local geometric regions. To refine current surface actions, we introduce multi-anchor local search (MALS), a lightweight sampling-based refinement strategy inspired by the cross-entropy method (CEM)~\cite{DeBoer2005CEM}.

The two lowest-merit valid initial candidates anchor separate fixed-material branches (Fig.~\ref{fig:cem-lite}(b)). Each branch samples four spacing--curvature actions from a local Gaussian and evaluates their terminal rollouts. The lowest-merit candidates among the anchor and valid samples update the distribution before four further samples are evaluated. Fewer valid anchors yield fewer branches. The maximum budget is \(6+8+8=22\) current-action evaluations per planning step; Supplement~1 specifies distribution initialization and updates. Figure~\ref{fig:cem-lite}(c) illustrates this refinement with prefix, specifications, and material fixed.

\begingroup\clubpenalty=10000\relax
Only the current surface of the lowest-merit valid candidate across all stages is committed. Ray tracing yields \(\mathbf s^{(t+1)}\), and planning repeats with updated history and budget. Without a valid rollout, the deterministic action is attempted subject to boundary checks. During generation from an empty prefix, the best terminally valid complete rollout is retained to replace an invalid final committed prescription. Generation fails if neither prescription is valid.
\par\endgroup

After generation, best-focus search adjusts only the final image gap within the interval permitted by the TTL bound to minimize mean polychromatic RMS spot radius across all evaluation fields. An axial scan precedes a one-dimensional Brent search when a valid bracket exists; otherwise, the best valid scanned position is retained. Rollout ranking uses the paraxial image plane; the final RMS spot radius is evaluated at the refocused shared image plane. Supplement~1 specifies search and ray sampling.

\subsection{Supervised policy training}

The Transformer is trained by teacher forcing. At surface step \(t\), the history contains the reference actions and materials from steps \(1,\ldots,t-1\). The current optical state is built by tracing the state bundle at \(\lambda_0\) through this reference prefix and applying Eqs.~\eqref{eq:state-ray} and~\eqref{eq:optical-state}. The remaining axial-length budget is computed from the same prefix and the requested TTL. Action and material sequences are shifted by one position before entering the history encoder, and causal attention prevents access to future labels. The model predicts the current continuous action and material from these inputs, with supervision at all 12 surface steps.

The continuous-action head is trained by minimizing the negative log-likelihood of the reference action under its predicted Gaussian mixture:
\begin{equation}
\ell^{\mathrm{cont}}_{it}
=
-\log\!\left[
\sum_{k=1}^{K}\alpha_{itk}
\mathcal N\!\left(
\widetilde{\mathbf a}_{i}^{(t)};
\widetilde{\boldsymbol\mu}_{itk},
\operatorname{diag}\!\left[\widetilde{\boldsymbol\sigma}_{itk}^{\,2}\right]
\right)\right],
\end{equation}
where \(\widetilde{\mathbf a}_{i}^{(t)}\) denotes the standardized continuous-action label for prescription \(i\) at step \(t\). The mixture weights \(\alpha_{itk}\), means \(\widetilde{\boldsymbol\mu}_{itk}\), and standard deviations \(\widetilde{\boldsymbol\sigma}_{itk}\) are predicted from the teacher-forced representation \(\mathbf z_i^{(t)}\); tildes indicate standardized action coordinates. The material head is trained using categorical cross-entropy,
\begin{equation}
\ell^{\mathrm{mat}}_{it}
=
-\log p_\theta\!\left(m_i^{(t)}\mid\mathbf z_i^{(t)}\right),
\end{equation}
where \(m_i^{(t)}\) is the reference material class.

For a minibatch \(\mathcal B\) of reference prescriptions, the supervised objective combines the two losses with equal coefficients and averages over prescriptions and surface steps:
\begin{equation}
\mathcal L_{\mathcal B}
=
\frac{1}{12|\mathcal B|}
\sum_{i\in\mathcal B}\sum_{t=1}^{12}
\left(\ell^{\mathrm{cont}}_{it}+\ell^{\mathrm{mat}}_{it}\right),
\end{equation}
where \(|\mathcal B|\) is the number of prescriptions in the minibatch. Continuous inputs and action targets use the frozen normalizers described above. The policy is trained from scratch using AdamW with an initial learning rate of \(3\times10^{-4}\), cosine learning-rate decay, and early stopping. Checkpoints are selected using validation negative log-likelihood, averaged first over steps and prescriptions within each condition and then equally across conditions. The policy parameters remain fixed during inference.

\begingroup\widowpenalty=10000\relax
\section{Results}
\label{sec:results}
\setlength{\textfloatsep}{12pt plus 2pt minus 2pt}
\setlength{\intextsep}{12pt plus 2pt minus 2pt}
\setlength{\floatsep}{10pt plus 2pt minus 2pt}

\subsection{Experimental setup}
\label{sec:results-setup}
\label{sec:results-generation}

\paragraph{Dataset and specification coverage.}
The training data were constructed from the LensMind optical lens design database~\cite{LensMindDatabase,Gao2025OptiNeuro}, together with derived and augmented samples, yielding 14,372 training and 885 validation prescription sequences. Evaluation uses a held-out test set of 100 specification requests kept strictly separate from training and checkpoint selection. In these five-input specifications (EFL, HFOV, TTL, F/\#, and BFL), TTL sets an upper bound, whereas BFL conditions the policy as a minimum-clearance target. For difficulty-stratified analysis, the 100 test specifications were divided into Hard and Easy subsets (50 each) by ranking requests in ascending F/\# and, for ties, descending HFOV; the resulting Hard subset spans faster apertures from F/1.8 to F/4.1 (median F/3.2), whereas the Easy subset spans F/4.1 to F/6.0 (median F/5.05), with comparable focal-length, field-of-view, and TTL ranges. Table~\ref{tab:results-coverage} summarizes the specification ranges across distinct five-input requests in the training and test sets (excluding validation conditions).

\begin{table}[!htbp]
\captionsetup{width=\linewidth}
\caption{Ranges of the five requested input specifications across the training and test sets.}
\label{tab:results-coverage}
\centering\small
\renewcommand{\arraystretch}{1.08}
\setlength{\tabcolsep}{6pt}
\begin{tabular*}{\textwidth}{@{\extracolsep{\fill}}ccccc@{}}
\hline
EFL (mm) & HFOV (deg) & TTL (mm) & F/\# & BFL (mm) \\
\hline
15--248 & 3--57 & 72--310 & 1.6--6.2 & 20--188 \\
\hline
\end{tabular*}
\end{table}

\paragraph{Implementation details.}
The reported 101-material SurfaceGen policy was trained with equal weight assigned to all training samples. Optical states are traced at the reference wavelength \(\lambda_0=588\)~nm, which is also used to compute paraxial EFL and BFL. For each surface step, the state samples three fields at \(0\), \(0.5\), and \(1.0\) times the requested HFOV, tracing one ray at the pupil center and eight rays at azimuths \(0^\circ,45^\circ,\ldots,315^\circ\) on a ring of normalized radius 0.8 (\(1\) at the pupil rim) per field. Additional details on state coordinate ordering, policy architecture, and inference are provided in Supplement~1 (S1--S4).

\paragraph{Baseline implementations.}
We compared SurfaceGen against two representative automated lens design baselines: LensNet~\cite{Cote2021LensNet}, a data-driven direct-generation method, and DeepLens~\cite{Yang2024DeepLens}, a physics-driven differentiable ray-tracing optimization framework. Both baselines were assessed using the common polychromatic imaging metric and success criterion defined below.

\textit{LensNet~\cite{Cote2021LensNet}.} LensNet directly predicts complete starting-point lens prescriptions from target specifications using a neural network trained on lens databases. We queried its public web interface with the requested EFL, F/\#, and HFOV for each test condition, selected the first returned design, and evaluated the exported prescription with its original virtual glasses and image plane retained, without additional local optimization.

\textit{DeepLens~\cite{Yang2024DeepLens} (v2.5.5).} DeepLens optimizes lens parameters from scratch via differentiable ray tracing and curriculum learning. Using DeepLens v2.5.5, we ran specification-driven optimization starting from one randomly initialized six-element spherical lens per test condition. Each run performed 7,300 optimization updates comprising paraxial warm-up, continuous-material optimization, and geometry refinement after catalog-glass matching, and the final prescription was evaluated after native on-axis refocusing at 588~nm.

\paragraph{Evaluation metrics.}
Imaging quality is evaluated using the mean polychromatic RMS spot radius (RMS Spot) over five field angles (0, 0.25, 0.5, 0.75, and 1.0 times the requested HFOV) and three equally weighted wavelengths (486, 588, and 656~nm), using 2,791 hexapolar pupil rays per field--wavelength pair (density 30). During generation, terminal evaluation in TOL and MALS and the shared best-focus search use the same fields and wavelengths with 331 hexapolar pupil rays per pair (density 10) for efficiency. The relative EFL error (\%) is defined as $100|\mathrm{EFL}_{\mathrm{meas}}/\mathrm{EFL}_{\mathrm{req}}-1|$.

For the cross-method comparison, a design is considered successful if at least one traced pupil ray reaches the image plane for every field--wavelength pair with finite EFL and RMS Spot, the relative EFL error is $\leq6\%$, and the mean RMS Spot is $\leq50$~$\mu$m. Success rates are computed over all 100 requested conditions (including failed requests), whereas RMS Spot statistics are computed over successful designs only. For internal SurfaceGen analyses (TTL tightening, ablation studies, and data scaling), generation validity follows the terminal ray-tracing, geometric clearance, and TTL compliance checks without a Spot cutoff, with validity rates computed over all requested conditions and Spot statistics over valid outputs only.

\subsection{Optical-state feedback and constraint adaptation}
\label{sec:results-feedback-adaptation}

\subsubsection{Optical-state ablation and design continuation under perturbations}
\label{sec:results-state-history}

To assess the contribution of explicit optical-state conditioning, we compared State + History with History-only on 100 conditions. Both models share the same training data, sample weights, optimization settings, random seed, six-layer 384-dimensional backbone, and 101-material vocabulary. Both use the same search and evaluation procedures. Completion success uses the generation-validity definition in Section~\ref{sec:results-setup}.

When generating complete lenses without perturbations, State + History and History-only produce valid designs for 100/100 and 99/100 conditions, respectively. Across the 99 jointly valid conditions, explicit state conditioning substantially improves imaging quality, reducing the median RMS Spot from 13.58 to 10.33~$\mu$m (a 23.9\% reduction) and the mean from 17.19 to 14.78~$\mu$m (Fig.~\ref{fig:results-state-history}(a)).

\begin{figure}[!tb]
\centering
\includegraphics[width=0.88\textwidth]{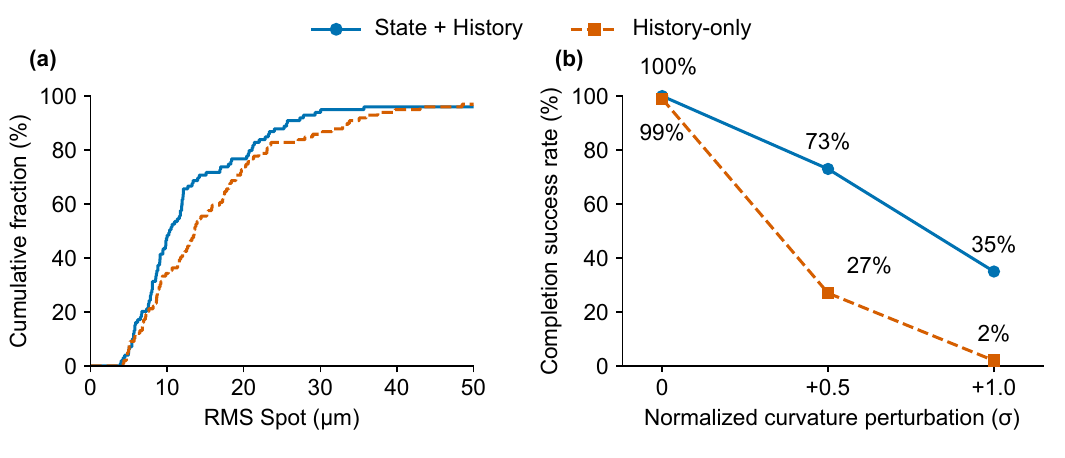}
\caption{Optical-state ablation: State + History versus History-only. (a) RMS Spot ECDFs for the same 99 conditions with jointly valid designs generated without perturbations. The horizontal axis is shown up to 50~$\mu$m (full range up to 112.76~$\mu$m). (b) Completion success after positive surface-6 curvature perturbations of $+0.5\sigma$ and $+1.0\sigma$, using identical policy-generated prefixes for both models and 100 conditions per setting. The point at 0 represents full generation without perturbations; connecting lines guide the eye.}
\label{fig:results-state-history}
\end{figure}

Successive optical surfaces are strongly coupled: a curvature deviation at an intermediate surface changes the positions and directions of rays entering subsequent surfaces, potentially rendering previously suitable downstream prescriptions infeasible. Reliable sequential lens design therefore requires continuing prescription generation from altered intermediate optical configurations, in addition to producing valid designs along nominal generation trajectories.

To evaluate this capability, we applied positive normalized curvature perturbations of $+0.5\sigma$ and $+1.0\sigma$ at surface 6 of policy-generated lens prefixes, with the perturbation scale $\sigma$ defined in Supplement~1, Sec.~S5. The perturbed prefixes were physically ray-traced again, and both policies completed surfaces 7--12 from identical perturbed prefixes using the same prefix-completion procedure. At $+0.5\sigma$, State + History achieves 73\% completion success versus 27\% for History-only, a 46-percentage-point difference (95\% paired CI: 36--56). At $+1.0\sigma$, success falls to 35\% and 2\%, respectively, retaining a 33-percentage-point advantage (95\% paired CI: 25--41; Fig.~\ref{fig:results-state-history}(b)). These intervals use condition-paired bootstrap resampling.

Thus, explicit optical-state conditioning improves both nominal imaging quality and continuation robustness after intermediate surface perturbations.

\subsubsection{Generation under tighter TTL constraints}
\label{sec:results-ttl}

To test whether SurfaceGen learns generalizable design strategies rather than memorizing fixed templates, we progressively tighten the maximum allowable TTL and examine whether the generated optical architectures adapt to stricter axial space constraints. For the same 100 test specifications, we independently generated lenses at TTL bounds of 95\%, 90\%, 85\%, and 80\% of the actual lengths achieved by the corresponding same-round 100\% generated baselines after best focus, keeping all other target specifications unchanged. All 400 prescriptions were generated from empty histories using the same checkpoint, random seed, candidate budget, and best-focus procedure, rather than sequentially compressing a single lens.

\begin{table}[!htbp]
\caption{Generation validity and best-focus imaging quality under tighter TTL constraints.}
\label{tab:results-ttl-response}
\centering\small
\renewcommand{\arraystretch}{1.12}
\setlength{\tabcolsep}{4pt}
\begin{tabular*}{0.86\textwidth}{@{\extracolsep{\fill}}rrr@{}}
\hline
Requested TTL/TTL$_{\mathrm{ref}}$ & Valid (\%) $\uparrow$ & Median RMS Spot ($\mu$m) $\downarrow$ \\
\hline
95\% & 97 & 13.11 \\
90\% & 97 & 14.21 \\
85\% & 91 & 14.93 \\
80\% & 85 & 16.79 \\
\hline
\end{tabular*}
\end{table}

Across the 95\%, 90\%, 85\%, and 80\% TTL bounds, 97, 97, 91, and 85 of 100 prescriptions remain valid, respectively, while median RMS Spot (evaluated at the saved best-focus image plane of each valid prescription) increases gradually from 13.11 to 16.79~$\mu$m (Table~\ref{tab:results-ttl-response}).

For the specification in Fig.~\ref{fig:results-ttl}, all four generated designs meet their tightened bounds. At the 80\% request, actual TTL drops from 178.20 to 137.59~mm and RMS Spot from 23.20 to 12.81~$\mu$m. Independent generation redistributes surface curvatures and axial spacings across the lens train, yielding a shorter design with improved polychromatic spot quality for this specification.

\begin{figure}[!tb]
\centering
\includegraphics[width=0.75\textwidth]{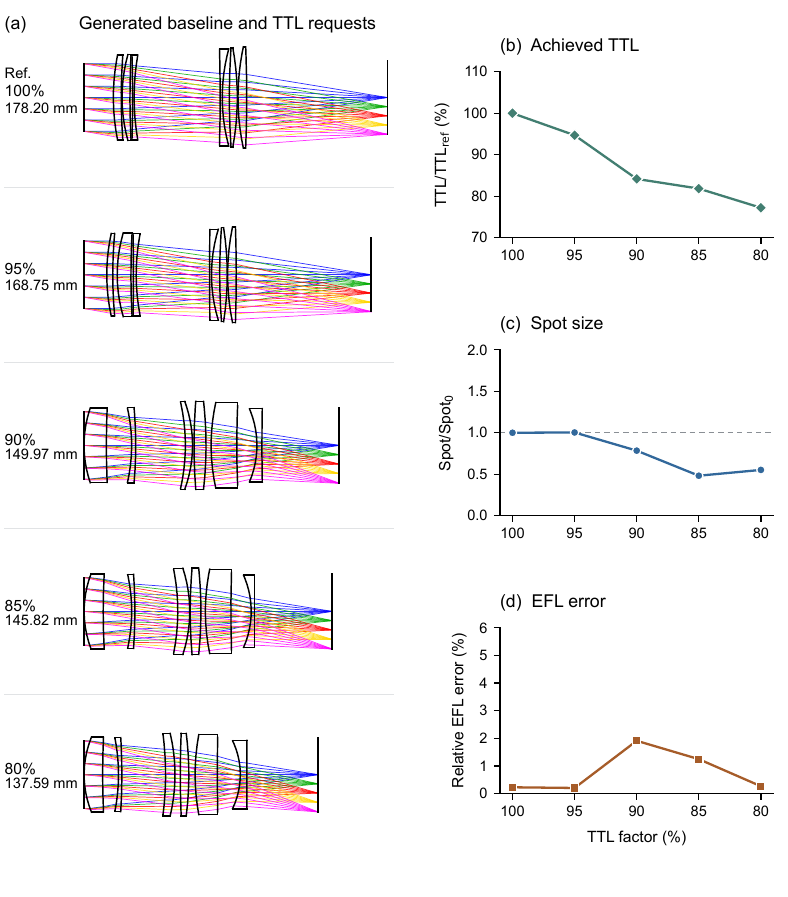}
\caption{TTL response for EFL = 123~mm, F/3.1, and HFOV = 10$^\circ$. The 100\% design is the same-round generated baseline (TTL$_{\mathrm{ref}}$ = 178.20~mm); 95--80\% denote independent requests relative to its achieved length. (a) Equal-scale layouts with five-field 588~nm rays and actual lengths. (b) TTL/TTL$_{\mathrm{ref}}$. (c) Five-field polychromatic Spot/Spot$_0$, with Spot$_0$ = 23.20~$\mu$m; dashed line, unity. (d) Relative EFL error.}
\label{fig:results-ttl}
\end{figure}

\FloatBarrier
\subsection{Comparison with existing methods}
\label{sec:results-performance}
\label{sec:results-comparison}

Across the 100 test specifications, SurfaceGen achieves a 96\% success rate under the common EFL--Spot criterion, compared with 75\% for LensNet and 20\% for DeepLens (Table~\ref{tab:results-comparison}; Fig.~\ref{fig:results-comparison}). Its advantage persists in the Hard subset, where 92\% of requests succeed (46/50) versus 58\% for LensNet and 2\% for DeepLens, demonstrating reliable generation in faster-aperture (lower F/\#) regimes. Among successful outputs, SurfaceGen achieves a median RMS Spot of 10.12~$\mu$m, 24.2\% lower than LensNet (13.34~$\mu$m) and 72.7\% lower than DeepLens (37.07~$\mu$m). It also achieves the lowest Spot P90 overall and in both Easy and Hard subsets, indicating tighter upper-tail control over spot radii.

\begin{table}[!htbp]
\caption{Success rates and spot quality for the full test set and the Easy/Hard subsets. Best results in each group are shown in bold.}
\label{tab:results-comparison}
\centering\small
\renewcommand{\arraystretch}{1.12}
\setlength{\tabcolsep}{4pt}
\begin{tabular*}{\textwidth}{@{\extracolsep{\fill}}llrrr@{}}
\hline
Group & Method & Success $\uparrow$ & Median RMS Spot ($\mu$m) $\downarrow$ & Spot P90 ($\mu$m) $\downarrow$ \\
\hline
Overall & \textbf{SurfaceGen (Ours)} & \textbf{96/100 (96\%)} & \textbf{10.12} & \textbf{23.67} \\
 & LensNet & 75/100 (75\%) & 13.34 & 35.49 \\
 & DeepLens & 20/100 (20\%) & 37.07 & 46.91 \\
\noalign{\vskip 2pt{\color{black!35}\hbox to \textwidth{\leaders\hbox{\rule{3pt}{0.35pt}\hskip 3pt}\hfill}}\vskip 2pt}
Easy & \textbf{SurfaceGen (Ours)} & \textbf{50/50 (100\%)} & \textbf{8.50} & \textbf{12.77} \\
 & LensNet & 46/50 (92\%) & 12.98 & 25.67 \\
 & DeepLens & 19/50 (38\%) & 36.94 & 46.55 \\
\noalign{\vskip 2pt{\color{black!35}\hbox to \textwidth{\leaders\hbox{\rule{3pt}{0.35pt}\hskip 3pt}\hfill}}\vskip 2pt}
Hard & \textbf{SurfaceGen (Ours)} & \textbf{46/50 (92\%)} & \textbf{14.65} & \textbf{27.56} \\
 & LensNet & 29/50 (58\%) & 19.31 & 43.48 \\
 & DeepLens & 1/50 (2\%) & 47.36 & 47.36 \\
\hline
\end{tabular*}
\end{table}

\begin{figure}[!htbp]
\centering
\includegraphics[width=0.82\textwidth]{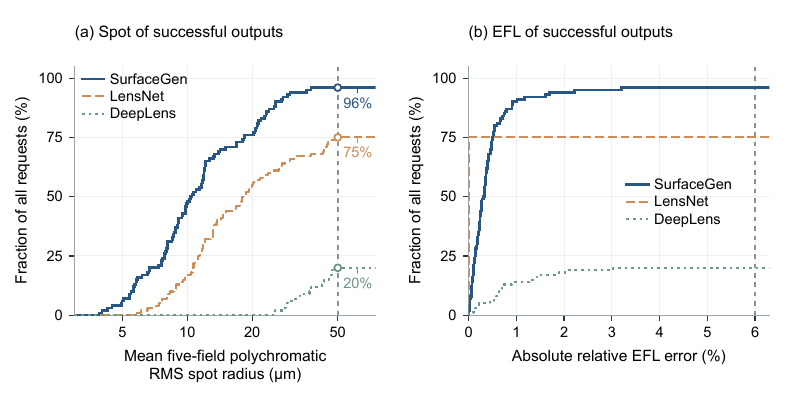}
\caption{Cross-method comparison. (a) Mean five-field polychromatic RMS spot radius. (b) Absolute relative EFL error. Curves count successful prescriptions up to each threshold, divided by all 100 requests; plateaus indicate success rates. Dashed lines mark the limits defined in Section~\ref{sec:results-setup}. The horizontal axis is logarithmic in (a) and linear in (b).}
\label{fig:results-comparison}
\end{figure}

All 100 DeepLens outputs meet the EFL tolerance, but 80 exceed the 50~$\mu$m Spot threshold, including 49 of 50 in the Hard subset. In the Hard subset, LensNet returns no matching prescription for 13 requests, and 8 of the remaining 37 designs exceed the 50~$\mu$m Spot threshold.

Figure~\ref{fig:results-representative} compares representative designs for an Easy specification (Case A) and a Hard specification (Case B). In Case B, the RMS radius from axis to field edge grows from 9.12 to 61.51~$\mu$m for LensNet and from 34.91 to 166.61~$\mu$m for DeepLens. SurfaceGen has the smallest five-field means in both cases (4.01 and 8.02~$\mu$m). Supplement~1 provides the full spot diagrams (Fig.~\ref{fig:workflow-spots}) and additional SurfaceGen layouts and spots (Section~S7).

\begin{figure}[!tb]
\centering
\includegraphics[width=0.88\textwidth]{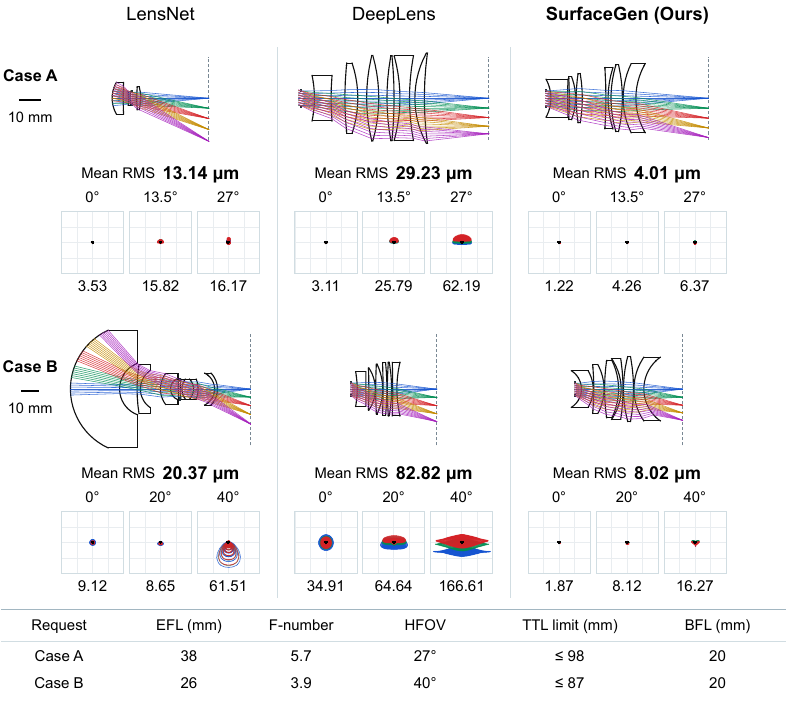}
\caption{Optical layouts and polychromatic spot diagrams for two design requests. Layouts share a common scale within each row. Bold values give the mean RMS spot radius over five fields. Values below the spots give the RMS radius at each displayed field ($\mu$m). All spot windows span $800\times800$~$\mu$m.}
\label{fig:results-representative}
\end{figure}

\subsection{Component ablation and data scaling}
\label{sec:results-ablation-scaling}

\subsubsection{Generation component ablation}
\label{sec:results-generation-ablation}

Using a fixed six-layer, 384-dimensional, 101-material Transformer checkpoint and the same 100 test specifications, we cumulatively enabled TOL, MALS, and best-focus adjustment to quantify the contribution of each inference component under the generation-validity criterion defined in Section~\ref{sec:results-setup}.

\begin{table}[!htb]
\caption{Cumulative ablation of SurfaceGen generation components. Best values in each column are shown in bold.}
\label{tab:results-generation-ablation}
\centering\small
\renewcommand{\arraystretch}{1.12}
\setlength{\tabcolsep}{4pt}
\begin{tabular*}{\textwidth}{@{\extracolsep{\fill}}lrrr@{}}
\hline
Configuration & Valid (\%) $\uparrow$ & Median RMS Spot ($\mu$m) $\downarrow$ & Spot P90 ($\mu$m) $\downarrow$ \\
\hline
Policy-only & 65 & 30.85 & 79.77 \\
+ TOL & \textbf{100} & 13.68 & 43.81 \\
+ MALS & \textbf{100} & 11.63 & 27.41 \\
+ Best-focus & \textbf{100} & \textbf{10.43} & \textbf{25.85} \\
\hline
\end{tabular*}
\end{table}

TOL raises validity from 65\% to 100\% (Table~\ref{tab:results-generation-ablation}). Across the 65 requests that yield valid outputs in both settings, mean RMS Spot decreases from 38.74 to 20.30~$\mu$m (47.6\%).

Across all 100 requests, MALS lowers median RMS Spot from 13.68 to 11.63~$\mu$m and P90 from 43.81 to 27.41~$\mu$m. Best-focus adjustment further lowers the median to 10.43~$\mu$m and P90 to 25.85~$\mu$m. Both stages retain 100\% validity.

\subsubsection{Effect of training dataset size}
\label{sec:results-data-scaling}

We assess the effect of training-set size using nested subsets of 1,000, 3,002, 5,002, and 10,000 prescription sequences, together with the full 14,372-sequence model. All models use the same Transformer architecture, decoding budget, and best-focus evaluation procedure, with validity following Section~\ref{sec:results-setup}.

Larger training sets improve generation quality and validity (Fig.~\ref{fig:results-data-scaling}). Median RMS Spot among valid outputs decreases from 35.17 to 10.43~$\mu$m from the smallest to the full dataset, while validity increases from 91\% to 100\%. This trend indicates that a larger and more diverse lens database enables the state-conditioned policy to learn richer surface-by-surface ray-modulation and aberration-balancing experience, highlighting the potential of SurfaceGen to scale to larger optical design databases.

\begin{figure}[!htb]
\centering
\includegraphics[width=0.92\textwidth]{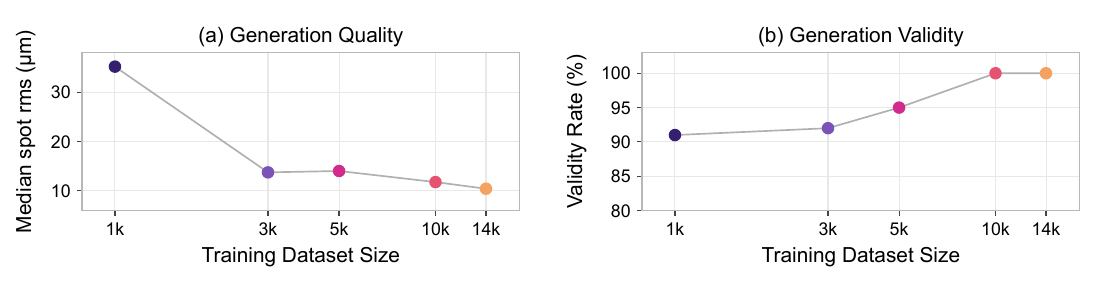}
\caption{Data scaling results. (a) Median best-focus RMS spot radius ($\mu$m) among valid outputs. (b) Generation validity rate. Horizontal axes are logarithmic.}
\label{fig:results-data-scaling}
\end{figure}
\FloatBarrier
\par\endgroup

\section{Conclusion}

We present SurfaceGen, a physics-guided framework for lens design and continuation one optical surface at a time. Because optical surfaces are strongly coupled, decisions made at earlier stages influence the behavior of subsequent surfaces and the performance of the complete system. Rather than predicting an entire prescription open-loop in a single pass, SurfaceGen progressively constructs and continues the optical system, using the existing prescription and its evolving ray-traced state to guide each new surface. By evaluating candidate continuations through physical rollouts, the framework further incorporates downstream optical performance and feasibility into each design decision. This combination of sequential construction and physical feedback enables the design process to account for evolving interactions between optical surfaces while supporting flexible continuation from partially constructed systems.

Experimental results demonstrate that SurfaceGen outperforms representative open-loop and iterative baselines in design success rate and imaging quality, while explicit optical-state feedback proves decisive for robust continuation after intermediate perturbations and adaptation under tighter total-track-length constraints.

Overall, this work demonstrates the value of closed-loop ray-tracing feedback for surface-by-surface optical design and continuation beyond static starting-point generation. The observed improvements with increasing training data motivate extending SurfaceGen to more diverse optical configurations, allowing larger and more varied prescription datasets to be leveraged to further improve design quality and robustness.

\begin{backmatter}
\emergencystretch=3em
\bmsection{Funding}
This work was supported by the China Postdoctoral Science Foundation\\(Grant No.~2026M790890).

\bmsection{Acknowledgments}
This work was also supported by the project ``Generative Optical Design Software Based on Large Language Models'' under the Industrial Technology Research Program of the Honghe Experimental Zone for Industry--Academia Collaboration of the College of Optical Science and Engineering, Zhejiang University, and the Zhejiang Key Laboratory of Optoelectronic Information Technology.

\bmsection{Disclosures}
The authors declare no conflicts of interest.

\bmsection{Data availability}
Data underlying the results presented in this paper are not publicly available at this time but may be obtained from the authors upon reasonable request.

\bmsection{Supplemental document}
See the Supplemental Material (Supplement~1) appended below for supporting content.
\end{backmatter}

\bibliography{references}

\clearpage
\begingroup
\clubpenalty=10000
\widowpenalty=10000
\renewcommand{\thetable}{S\arabic{table}}
\renewcommand{\theHtable}{S\arabic{table}}
\setcounter{table}{0}
\renewcommand{\thefigure}{S\arabic{figure}}
\renewcommand{\theHfigure}{S\arabic{figure}}
\setcounter{figure}{0}

\section*{Supplemental Material}

\subsection*{S1. State ordering and policy architecture}

The normalized pupil coordinates are ordered as
\[
(0, 0),\ (0.8, 0),\ (0, 0.8),\ (-0.8, 0),\ (0,-0.8),
\]
\[
(u,u),\ (-u,u),\ (-u,-u),\ (u,-u),\qquad u=0.8/\sqrt{2}.
\]
The three state fields are ordered by increasing field magnitude (0, 0.5, and 1.0 times the requested HFOV), as specified in main-text Section~\ref{sec:results-setup}. The field--pupil--feature flattening fixes the 135 state-input positions. Invalid physical features are zero-filled before step-specific standardization, and the standardized vector is passed directly to the policy.

The policy uses six pre-normalized decoder layers, a 384-dimensional embedding, six attention heads per layer, a feed-forward dimension of 1536, and dropout 0.1. Decoder sublayers use residual connections and GELU feed-forward activations. The action, specification-value, state, and budget encoders each have two linear layers with hidden and output dimensions 384 and an intervening SiLU activation. History outputs are layer-normalized before fusion. The fusion module applies layer normalization to the concatenated budget, history, and state embeddings, then a linear projection and SiLU, followed by output layer normalization. The five-component mixture density network (MDN) has diagonal covariances, with predicted log-scales clipped to $[-7, 4]$ before exponentiation to obtain standardized standard deviations. The categorical material head and MDN share the fused representation, with full support over all 101 material tokens.

\subsection*{S2. Policy candidates and frozen perturbations}

The dimensionless physical action is $\mathbf a=[d/\mathrm{EFL}_{\mathrm{req}},c\mathrm{EFL}_{\mathrm{req}}]$, and $\widetilde{\mathbf a}$ is its step-wise standardized representation. Deterministic candidates use MDN component means, ranked with material choices by $\log\alpha_k+\log p(m\mid\mathbf z)$; the highest-ranked candidate defines greedy rollout continuations and fallback actions.

The diverse pool combines the four deterministic candidates with each of five component means and its four coordinate-wise offsets ($\pm0.5$ component standard deviations in standardized space), paired with the two highest-probability materials. After deduplication, candidates are ranked by $\log p(\widetilde{\mathbf a}\mid\mathbf z)+\log p(m\mid\mathbf z)$ and reduced to the top 12, retaining the original highest-ranked deterministic candidate. Starting from this candidate, greedy maximin selection adds three actions using the pairwise distance $d_{ij}=\|\widetilde{\mathbf a}_i-\widetilde{\mathbf a}_j\|_2+0.5\,\mathbb{I}[m_i\neq m_j]$, where $\mathbb{I}[\cdot]$ is the indicator function and the $+0.5$ offset promotes material diversity.

Two further initial (stage-1) candidates retain the deterministic material and perturb the action along the principal covariance axis:
\[
\mathbf a_{\mathrm{det}}\pm0.35\sqrt{\lambda_{\max}(C_t)}\,\mathbf v_{\max}(C_t).
\]
Here $C_t$ is the step-wise covariance of label-minus-prediction errors in dimensionless physical coordinates. The matrices are estimated from training data and kept fixed across all evaluation conditions. The principal-axis perturbations complement the four policy candidates, giving six stage-1 actions.

\subsection*{S3. Multi-anchor local search (MALS)}

The two lowest-merit valid stage-1 actions initialize independent branches, each fixing its anchor material and searching continuous actions in dimensionless physical coordinates. For anchor $\mathbf a_0$, initialization is $\boldsymbol\mu_0=\mathbf a_0$ and $\Sigma_0=\operatorname{diag}(\boldsymbol{\sigma}_{\mathrm{init}}^{\,2})$. The associated MDN component's standardized standard deviations $\boldsymbol{\sigma}_{\mathrm{init}}$ (using the log-scale clipping in S1) are used directly as heuristic initial search scales (subsequently adapted by the covariance update in physical coordinates); when unavailable, $\boldsymbol{\sigma}_{\mathrm{init}}=\sqrt{\operatorname{diag}(C_t)}$.

Each branch draws four Gaussian samples and selects the two lowest-merit valid actions from the samples and anchor. With elite weights $2/3$ and $1/3$, the weighted mean and covariance about that mean are each blended equally with their previous values. The blended covariance is whitened by the previous covariance, its eigenvalues clipped to $[0.25,2]$, and transformed back. Four further samples are then evaluated: eight per branch, giving at most 22 current-action evaluations including stage 1. Duplicate actions within a planning step are redrawn. Fixed random seeds ensure reproducible sampling.

One valid anchor yields one branch; if no candidate in stage 1 is valid, MALS is skipped and the deterministic action is attempted for a single-step commit. If only the anchor is valid during the update, it becomes the new mean and the covariance is retained. The best valid complete rollout is tracked throughout generation and replaces an invalid committed final prescription when available; a valid committed prescription is retained.

\subsection*{S4. Apertures, terminal sampling, and shared best focus}

As defined in main-text Eq.~\eqref{eq:terminal-merit}, the terminal merit weights EFL and F/\# relative errors with 6\% normalization scales as soft penalties alongside the polychromatic spot term.

Clear-aperture probes use the five evaluation fields, three evaluation wavelengths, the pupil center, and five normalized pupil rings at radii $j/5$, $j=1,\ldots, 5$, each with 24 equally spaced azimuths. The probe is traced with aperture clipping disabled. At each newly generated surface, the maximum valid transverse ray height $r_{\max}$ determines its clear semi-diameter,
\[
r_{\mathrm{clear}}=\max(2~\mathrm{mm},\, 1.05r_{\max}+0.5~\mathrm{mm}).
\]
Solved prefix apertures are retained. Adjacent-surface thickness is evaluated at 33 uniformly spaced radii between zero and the smaller of the two clear semi-diameters. Undefined spherical sag or insufficient local thickness rejects the completed system.

Spot sampling uses hexapolar rings. Ring $j$ contains $6j$ rays, giving $1+3D(D+1)$ sampled pupil rays at density $D$. As stated in main-text Section~\ref{sec:results-setup}, terminal evaluation and best-focus search use $D=10$ (331 rays per field--wavelength pair), whereas final reporting uses $D=30$ (2,791 rays per pair). Additional chief rays locate each field's reference-wavelength image point and are excluded from both the spot-radius statistics and their sampled-ray denominator. Terminal validity requires at least one valid sampled pupil ray for every field--wavelength pair.

Best focus changes only the final image gap $q$, keeping all other prescription parameters fixed. The search is restricted to the feasible axial interval recorded for each prescription. The initial search half-width about the paraxial BFL is $\max(2~\mathrm{mm}, 0.1|\mathrm{BFL}|)$. A 21-point scan seeks a valid bracket; otherwise the half-width doubles, until a legal boundary is reached or 12 scans are completed. A bracketed Brent search uses at most 80 iterations. Without a usable bracket, the best valid scanned plane is retained.

\subsection*{S5. Curvature perturbation protocol}

In the perturbation study of main-text Section~\ref{sec:results-state-history}, only the curvature of surface 6 is shifted by $+0.5\sigma$ or $+1.0\sigma$ in dimensionless coordinates. Here $\sigma\approx1.1887$ is the population standard deviation of $c^{(6)}\mathrm{EFL}_{\mathrm{req}}$ over the training prescriptions, before action standardization. For $\epsilon\in\{0.5,1.0\}$, the physical curvature increment is $\Delta c^{(6)}=\epsilon\sigma/\mathrm{EFL}_{\mathrm{req}}$. All models and test conditions use the same $\sigma$; all other prescription-prefix parameters and requested specifications remain unchanged.

\clearpage
\subsection*{S6. Complete five-field spot diagrams}

\begin{figure}[H]
\centering
\includegraphics[width=\textwidth,height=0.78\textheight,keepaspectratio]{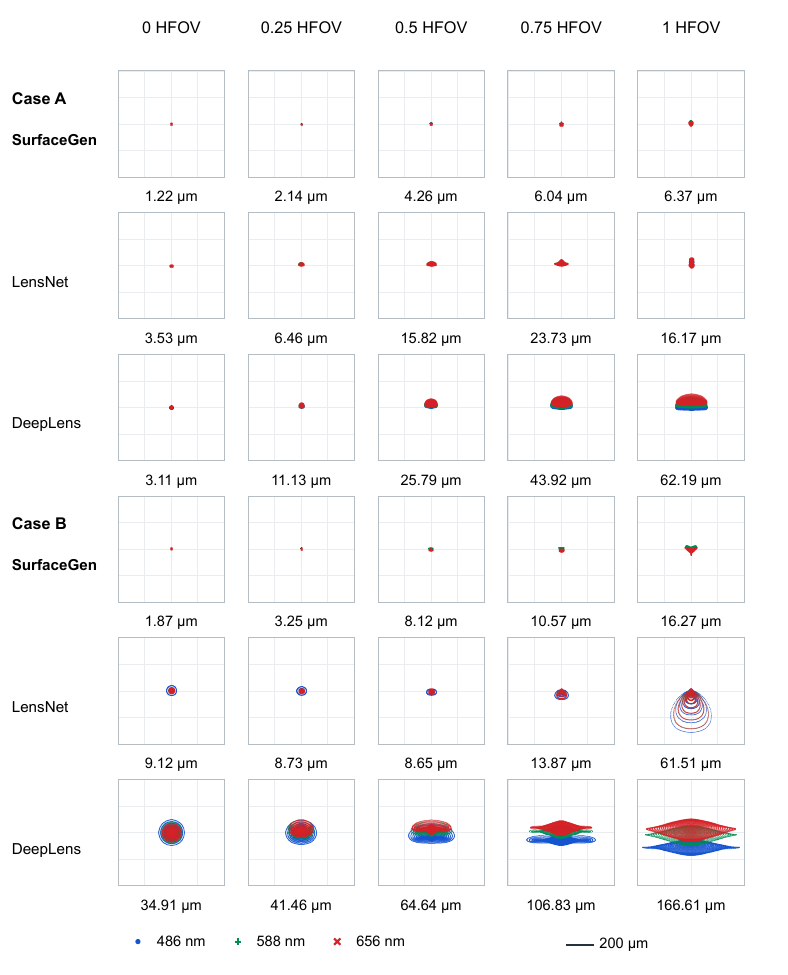}
\caption{Complete five-field spot diagrams for main-text Fig.~\ref{fig:results-representative}. Windows span $800\times800$~$\mu$m and the scale bar is 200~$\mu$m. Each window is centered on the 588~nm chief-ray origin. Numbers give field-wise RMS radii at the saved image planes.}
\label{fig:workflow-spots}
\end{figure}

\clearpage
\subsection*{S7. Layouts across requested specifications}

We present 12 lens designs generated by SurfaceGen spanning a broad range of test specifications, including different focal lengths, fields of view, f-numbers, and total-length constraints. Figures~\ref{fig:supp-layout-portfolio-af} and~\ref{fig:supp-layout-portfolio-gl} show the optical layouts and corresponding five-field polychromatic spot diagrams (Cases I--XII).

\begin{figure}[H]
\centering
\includegraphics[width=0.94\textwidth]{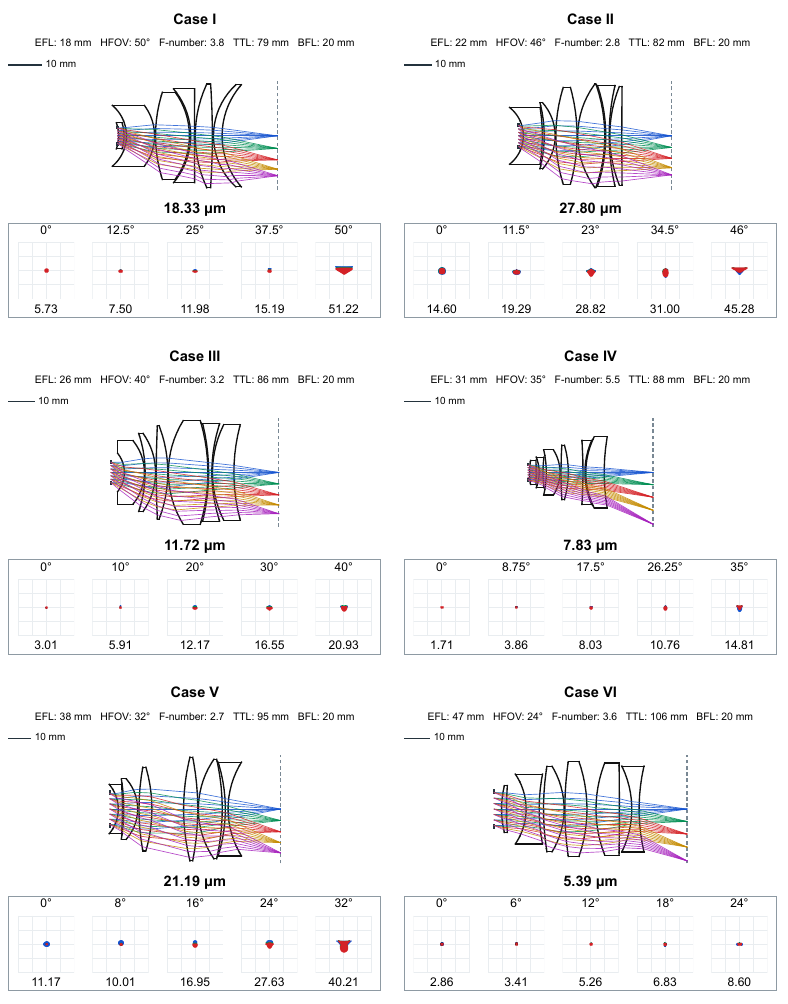}
\caption{SurfaceGen layouts and five-field spots for Cases I--VI. Bold values above each spot strip give five-field mean RMS radii; labels above the spots give field angles and numbers below give field RMS radii ($\mu$m). Windows span $800\times800$~$\mu$m, matching main-text Fig.~\ref{fig:results-representative}. Colors follow Fig.~\ref{fig:workflow-spots}; each window is centered on the 588~nm chief-ray origin.}
\label{fig:supp-layout-portfolio-af}
\end{figure}

\clearpage
\begin{figure}[H]
\centering
\includegraphics[width=0.94\textwidth]{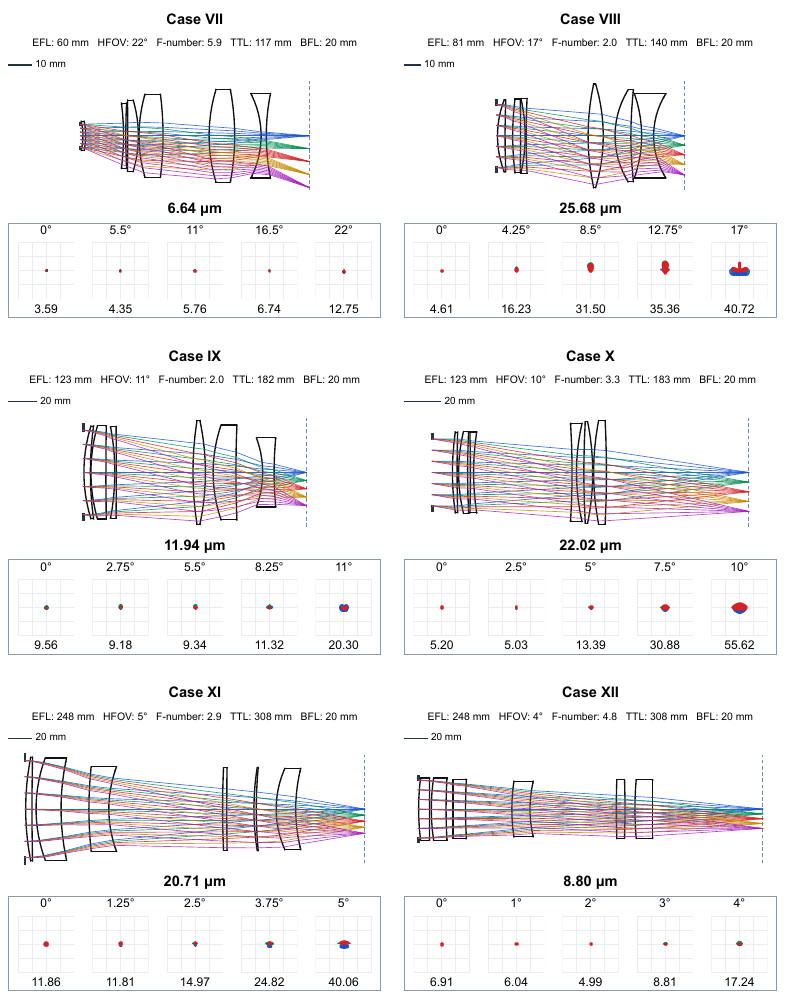}
\caption{SurfaceGen layouts and five-field spots for Cases VII--XII. Field labels, colors, window sizes, and RMS annotations follow Fig.~\ref{fig:supp-layout-portfolio-af}.}
\label{fig:supp-layout-portfolio-gl}
\end{figure}
\par\endgroup

\end{document}